\documentclass[letterpaper,twocolumn,10pt]{article}

\usepackage{iftex}
\ifXeTeX
  \usepackage{microtype}
  \expandafter\def\csname opt@microtype.sty\endcsname{kerning,spacing}
  \expandafter\def\csname ver@breakurl.sty\endcsname{2013/04/10}
  \AtBeginDocument{}
\fi
\usepackage{config/usenix}

\usepackage{graphicx}
\usepackage{subcaption}
\usepackage{booktabs}
\usepackage{colortbl}
\usepackage{multirow}
\usepackage{array}
\usepackage{amsmath}
\usepackage{amssymb}
\usepackage{xspace}
\usepackage{pifont}
\usepackage{algorithm}
\usepackage[noend]{algpseudocode}
\usepackage{enumitem}
\usepackage{xurl}
\usepackage{listings}
\usepackage[scaled=0.86]{zi4}
\usepackage{iftex}

\graphicspath{{figpdfs/}}

\usepackage{iftex}
\ifXeTeX
  \AtBeginDocument{%
    \usepackage{newtxtext}%
    \newfontfamily\figinterbold{Inter-Bold.otf}%
  }
\else
  \newcommand{\figinterbold}{\fontfamily{Inter-LF}\fontseries{b}}
\fi

\usepackage{cleveref}

\crefname{figure}{fig.}{figs.}
\Crefname{figure}{Fig.}{Figs.}
\crefname{algorithm}{alg.}{algs.}
\Crefname{algorithm}{Algorithm}{Algorithms}
\crefname{lstlisting}{listing}{listings}
\Crefname{lstlisting}{Listing}{Listings}

\crefformat{section}{\S#2#1#3}
\Crefformat{section}{\S#2#1#3}
\crefmultiformat{section}{\S#2#1#3}{ and \S#2#1#3}{, \S#2#1#3}{, and \S#2#1#3}
\crefformat{subsection}{\S#2#1#3}
\Crefformat{subsection}{\S#2#1#3}
\crefmultiformat{subsection}{\S#2#1#3}{ and \S#2#1#3}{, \S#2#1#3}{, and \S#2#1#3}
\crefformat{subsubsection}{\S#2#1#3}
\Crefformat{subsubsection}{\S#2#1#3}
\crefmultiformat{subsubsection}{\S#2#1#3}{ and \S#2#1#3}{, \S#2#1#3}{, and \S#2#1#3}

\newcommand{\sys}{\mbox{\textsc{LoopServe}}\xspace}

\newcommand{\repo}[1]{\footnote{\href{https://github.com/#1}{\url{github.com/#1}}}}

\definecolor{figink}{HTML}{111111}

\definecolor{tblctrl}{HTML}{C00000}
\definecolor{tblexec}{HTML}{3F5E96}
\definecolor{tblmem}{HTML}{1D5F62}
\definecolor{tblgen}{HTML}{E6ECF6}
\definecolor{tblsub}{HTML}{F2F4F8}

\begin{document}

\title{\Large \bf \sys: Efficient Serving of\\Looped Language Models at Loop-Step Granularity}

\author{
{\rm Sukmin Cho \quad Jihoon Kim \quad Seungjae Moon \quad Sangjin Choi \quad Youngjin Kwon\thanks{Corresponding author.}}\\[3pt]
Korea Advanced Institute of Science and Technology (KAIST)\\[2pt]
{\small\ttfamily \{smcho, jhkim, sjchoi, yjkwon\}@casys.kaist.ac.kr \quad sjmoon09@kaist.ac.kr}
}

\maketitle

\begin{abstract}
Looped language models (LoopLMs) iterate a weight-shared Transformer block
across multiple loop steps per token, and adaptive-depth decoding varies that
depth per request or per token. Existing LLM serving systems schedule only at
inter-token boundaries and treat each token as a black box. Preserving exact
per-step semantics across diverse LoopLMs, depth modes, and step-indexed 2D KV
policies forces prior systems into model-specific patches, while naive exact
step batching still loses 36--76\,\% of GPU time to coupled control, execution,
and memory bubbles. We present \sys, a serving system that inserts a
dedicated intra-token \emph{Step Layer} below an unchanged \emph{Token
Layer}. Models bind their policies through a declarative \emph{loop
specification}, separating model diversity from one single-writer, host-owned
\emph{Step State}. Over this unified state, \sys coordinates a dedicated host
Control Core, bucketed wave dispatch, and zero-copy 2D KV translation. Across
four LoopLMs, \sys raises active-kernel GPU time to 77--90\,\% and achieves
1.69$\times$ geomean capacity over unmodified fixed-depth vLLM under
per-request depth, plus 1.38--1.80$\times$ under iso-accuracy early exit on
dense models. Under identical adaptive criteria, it supports 2.0$\times$
geomean higher request rates than loop-sglang and 2.7$\times$ over patched vLLM
at matched latency. The same system binds exact adaptive self-speculation in 15
LoopSpec lines, achieving 1.55$\times$ geomean capacity over fixed-depth vLLM
and up to 23.8\,\% higher saturation throughput than static self-speculation.
\end{abstract}

\section{Introduction}
\label{sec:intro}

\begin{figure*}[t]
  \centering
  \includegraphics[width=\textwidth]{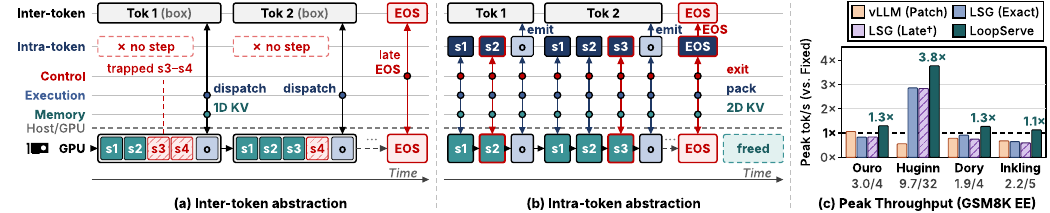}
  \caption{Intra-token serving abstraction and GSM8K peak throughput. (a)~Inter-token serving coordinates planes only at token boundaries, wasting steps $s_3$--$s_4$. (b)~\sys coordinates all three planes jointly each step behind one Step Layer. (c)~GSM8K early-exit peak throughput at saturation for patched vLLM, exact and 1-step-late$^\dagger$ loop-sglang (LSG), and \sys normalized to fixed-depth vLLM (1$\times$ line), with mean vs.\ max steps ($E[d]/D_{\max}$) under each model (\Cref{sec:eval-e2e}).}
  \label{fig:abstraction-shift}
\end{figure*}

\emph{Looped language models} (LoopLMs) have emerged as a third scaling axis for
LLM inference alongside parameter
scaling~\cite{kaplan2020scaling,hoffmann2022empirical} and output-token
reasoning~\cite{wei2022chain,guo2025deepseekr1,snell2025scaling}. As parameter
growth reaches GPU memory limits and long chain-of-thought traces increase
end-to-end latency in proportion to output length, LoopLMs scale per-token
compute depth. They iterate a
weight-shared Transformer \emph{loop body} across multiple \emph{loop
steps} between optional non-loop
layers~\cite{dehghani2019universal,bae2025relaxed,bae2025mixtureofrecursions,geiping2025scaling}.
This architecture now spans both research and production deployments. Compact
looped models such as Ouro~\cite{zhu2026scaling},
Huginn~\cite{geiping2025scaling}, and Dory~\cite{fishman2026dory} match much
larger dense models using fewer parameters and output tokens. Production models now include open-weight Inkling~2 Mini with vLLM
support~\cite{thinkingmachines2026inkling,vllm2026inkling} and closed-weight
GLM-5.4~\cite{zai2026glm54}, alongside a growing class of looped-MoE and
hybrid
architectures~\cite{ladhak2026elastic,he2026loom,huang2026looped,vendrell2026melt,deng2026lt2}.
Today, these production deployments run at fixed depth by unrolling loop
iterations into a static sequence of vLLM layers.

Realizing the full efficiency of LoopLMs demands \emph{intra-token
variable-depth serving}. Running every token at fixed depth~$D_{\max}$ scales time per output token
(TPOT) linearly with~$D_{\max}$ and wastes compute on easy tokens.
Adaptive-depth decoding reduces this cost through per-request depth
tiers~\cite{fishman2026dory}, per-step early
exit~\cite{zhu2026scaling,geiping2025scaling}, and token
routing~\cite{bae2025mixtureofrecursions}, while training-free self-speculative
decoding~\cite{ha2026wavefront,cho2026loopspec,liu2026loopahead,du2026copyloop,fishman2026dory}
accelerates fixed-depth models without retraining while preserving exact
full-depth outputs. Concurrent tokens vary in loop depth and can
exit or trigger rollback at any step.

\paragraph{Why token-level serving fails.}
Existing LLM serving
systems~\cite{yu2022orca,kwon2023efficient,zheng2024sglang,zhu2025nanoflow}
treat each token as a black box and coordinate Control, Execution, and Memory
only at \emph{inter-token} boundaries under loose coupling
(\Cref{fig:abstraction-shift}a). However, LoopLMs break this loose coupling. Once
concurrent tokens exit at different steps, every loop step couples all three
planes inside each token. After each step, Control checks exits and free KV
cache before advancing remaining tokens. Execution batches tokens at different
steps on shared weights alongside non-loop layers, while Memory
manages KV cache indexed by position and step, or \emph{2D KV cache}.
Since each plane feeds the next, all three remain tightly coupled.

Recent LoopLM serving
systems~\cite{schwethelm2026depthadaptive,schwethelm2026loopsglang,lu2026exactloop,infermatrix2026vllmrlt}
batch active loop steps across concurrent requests, yet move only Execution to
the step boundary while leaving Control and Memory at the token level. Forming
the next step's batch requires knowing which tokens exit and how much KV cache
must be allocated. To preserve exact outputs, existing runtimes stall the GPU
every step while waiting for token-level host scheduling and KV cache
allocation. Alternatively, deferring exit decisions avoids waiting, yet
executes unnecessary loop steps and changes model outputs. Meanwhile,
token-level memory management cannot track or reclaim variable per-step KV
cache dynamically, wasting GPU memory and limiting batch size. These
inefficiencies stem from a single root cause. Existing systems treat Control,
Execution, and Memory independently even though adaptive-depth LoopLMs tightly
couple all three planes at every loop step. Whereas Orca~\cite{yu2022orca} introduced an \emph{inter-token} serving
abstraction under loose coupling, LoopLM serving requires an \emph{intra-token
serving abstraction} that coordinates all three planes across diverse models
and policies (\Cref{fig:abstraction-shift}b, \Cref{sec:motiv}).

\paragraph{Designing an intra-token abstraction is challenging.}
Coordinating all three planes at every loop step without sacrificing GPU
utilization introduces three coupled challenges. First, on Control, moving
scheduling decisions from tokens to loop steps shrinks the decision interval to
hundreds of microseconds. A host--GPU round trip to a conventional scheduler at
every step exposes control latency comparable to GPU compute time and stalls
the GPU. Second, on Execution, concurrent requests no longer require the same
layer execution at each step. Some continue the shared loop body while others
exit into non-loop layers or start new tokens, making it difficult to execute
these mixed batches efficiently using static CUDA graphs. Third, on Memory, KV
cache grows along both token positions and loop steps, and its lifetime changes
dynamically with per-step exit and speculation events. Under fixed-size KV
blocks, these irregular event-driven lifetimes cause severe 2D KV cache
fragmentation and cap batch size. Across four LoopLMs on vLLM, handling these
three challenges naively wastes 36--76\,\% of GPU time, and optimizing any
single plane only shifts stalls onto the other two (\Cref{sec:motiv-gap}).

\paragraph{A Step Layer for generality and performance.}
Our key idea is a dedicated serving layer at the loop-step boundary. \sys
separates model and policy diversity into a declarative specification while
coordinating Control, Execution, and 2D KV cache jointly through one
host-owned \emph{Step State}
(\Cref{sec:motiv-opportunity,sec:design,sec:impl}, \Cref{tab:step-interface}).
Three principles guide this abstraction.
\textbf{(P1)~Layered step boundary.} \sys places a dedicated \emph{Step
Layer} below an unchanged \emph{Token Layer}, keeping request admission,
queueing, and EOS at the inter-token boundary (\Cref{fig:abstraction-shift}b).
\textbf{(P2)~Declarative loop specification.} Separating policy from mechanism,
models declare layer topology, step bounds, exit criteria, and 2D KV policies
at load time, generalizing across architectures and adaptive-depth modes
without modifying the runtime core.
\textbf{(P3)~Unified Step State.} \sys consolidates per-step state for all three
planes into one compact, single-writer host structure, letting them coordinate
each step via core ops while preserving exact outputs.

This abstraction directly enables three core mechanisms under 0.9\,\% control
overhead (\Cref{sec:eval-analysis}).
\textbf{(1)~Dedicated Host Control Core} uses single-writer ownership over
pinned memory to keep Step State L1-resident and reduce each host--GPU pass
from 466--996\,$\mu$s to one 18--24\,$\mu$s round trip. It matches
GPU-resident schedulers~\cite{liu2025drex,da2026vskipper} while staying unified
with host slot admission and global KV allocation (\Cref{sec:design-when}).
\textbf{(2)~Plan-driven bucketed wave dispatch} relies on host-owned Step State
so GPU graphs remain step-agnostic, replacing combinatorial per-mix capture
with a linear set of 35 width buckets covering mixed-depth bodies, in-wave
non-loop layers, and exit checks (\Cref{sec:design-wave}).
\textbf{(3)~On-demand 2D KV management} builds on exact per-step exit commits
to install zero-copy exit aliases and $O(1)$ rollbacks over page-size-1 logical
mappings backed by 16-token physical blocks. Unmodified FA3 runs within 3.9\,\%
of page-size-16 while eliminating 14--46\,pp of fragmentation and HBM copies
(\Cref{sec:design-kv}).

\paragraph{Implementation and key results.}
We implement \sys on vLLM~\cite{kwon2023efficient} and evaluate it across four
public LoopLM families, Ouro~\cite{zhu2026scaling},
Huginn~\cite{geiping2025scaling}, Dory~\cite{fishman2026dory}, and
Inkling~2 Mini~\cite{thinkingmachines2026inkling}, on
GSM8K~\cite{cobbe2021gsm8k} and ShareGPT~\cite{sharegpt2023} (\Cref{sec:eval}).
By eliminating per-step GPU stalls, \sys raises active-kernel GPU time to 77--90\,\%.
As a result, it supports 2.0$\times$ geomean higher request rates than
loop-sglang~\cite{schwethelm2026depthadaptive,schwethelm2026loopsglang} and
2.7$\times$ over patched vLLM while reducing P99 latency 3.0--8.1$\times$ over both.
It achieves 1.1--3.8$\times$ GSM8K peak throughput over fixed-depth vLLM
(\Cref{fig:abstraction-shift}c), and 1.38--1.80$\times$ capacity on dense
models within 1.0\,pp of fixed-depth accuracy. Through LoopSpec and load-time validation, one runtime serves all four models
across per-request depth, early exit, and self-speculation under exact per-step
semantics. Binding adaptive self-speculation in 15 lines achieves 1.55$\times$
capacity over fixed-depth vLLM and up to 23.8\,\% higher saturation throughput
than static self-speculation.

We make three contributions:
\begin{itemize}[leftmargin=*]
\item \textbf{Intra-token serving abstraction (\Cref{sec:motiv,sec:design-def}).}
  We characterize three-plane coupling and its coupled GPU stalls in LoopLMs,
  and define a Step Layer abstraction that separates policy diversity from
  per-step execution.
\item \textbf{Step Layer runtime (\Cref{sec:design,sec:impl}).}
  We build \sys around a host Control Core, plan-driven bucketed wave dispatch,
  and on-demand 2D KV management coordinating all planes under 0.9\,\% overhead.
\item \textbf{Declarative loop specification (\Cref{sec:design-def,sec:design-selfconfig,sec:eval}).}
  We design LoopSpec so LoopLMs, depth modes, and 2D KV policies bind in
  9--122 lines without per-model forks.
\end{itemize}

\section{Background}
\label{sec:background}

\begin{figure}[t]
  \centering
  \includegraphics[width=\columnwidth]{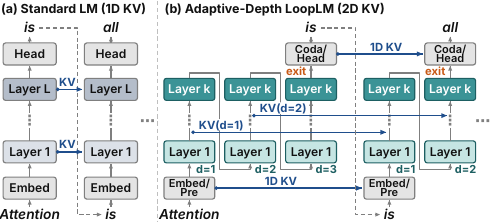}
  \caption{Token decoding in (a)~a standard LM (1D KV) vs.\ (b)~an adaptive-depth LoopLM (\Cref{sec:background}) pairing 1D prelude/coda layers with a weight-shared loop body and 2D KV cache.}
  \label{fig:looped-arch}
\end{figure}

\paragraph{LoopLMs and adaptive-depth decoding.}
Whereas a standard LM executes $L$ distinct Transformer layers once per
token~\cite{brown2020language,fedus2022switch}, a LoopLM repeats a
weight-shared \emph{loop body} for $d$ \emph{loop steps} per
token~\cite{dehghani2019universal,geiping2025scaling,bae2025mixtureofrecursions}
between an optional non-loop \emph{prelude} and \emph{coda}
(\Cref{fig:looped-arch}). Since each loop step produces distinct KV cache
entries despite sharing weights, the KV cache gains a step dimension alongside
token position. Models manage this 2D KV cache under two families of policies.
Some preserve every executed step's KV cache and alias later steps $i > e$ to an
early-exited token's step-$e$ entry under \emph{per-loop} KV cache, which becomes
deeply \emph{ragged} across tokens~\cite{mishra2026enabling}. Others overwrite per-step KV cache in place under
\emph{last-loop}~\cite{ladhak2026elastic} or \emph{cyclic} policies. Dense models~\cite{zhu2026scaling,geiping2025scaling,fishman2026dory},
production looped MoEs~\cite{thinkingmachines2026inkling,zai2026glm54},
and emerging multi-loop or hybrid
designs~\cite{huang2026looped,vendrell2026melt,he2026loom}
already span diverse architectures. They vary in non-loop depth, inter-step
residual connections, KV policies, and short convolutions
(\Cref{tab:general-vs-specific}).

Sequential loop steps scale per-token latency linearly. To reduce this overhead,
deployments rely on three adaptive-depth modes that either reduce mean depth
$E[d] < D_{\max}$ or amortize full-depth steps in parallel.
\textbf{(1)~Per-request depth} fixes a per-request step count $d_r$ at admission for latency--quality
tiers. \textbf{(2)~Per-step early exit} evaluates an exit criterion after each step,
such as a learned gate, KL divergence, or output entropy, and emits at
step~$e \le D_{\max}$. \textbf{(3)~Self-speculative decoding} preserves full
depth by drafting tokens at shallow depth and verifying them in parallel at $D_{\max}$
on shared
weights~\cite{ha2026wavefront,cho2026loopspec,liu2026loopahead,du2026copyloop,fishman2026dory}.
This space continues to expand, including elastic task-level
recurrence~\cite{ladhak2026elastic} and future SLO-aware or
difficulty-adaptive policies. All these policies cause \emph{mixed-depth
inference} across concurrent tokens.

\begin{figure}[t]
  \centering
  \includegraphics[width=\columnwidth]{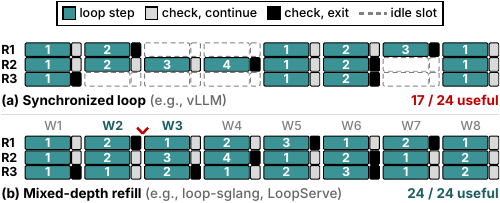}
  \caption{LoopLM batching across $R_1$--$R_3$. (a)~Inter-token iterations idle exited slots (17/24 useful). (b)~Mixed-depth step refill keeps all 24/24 slot-steps busy across waves \textsf{W1}--\textsf{W8}. \Cref{sec:motiv-setting} traces the marked \textsf{W2}--\textsf{W3} boundary.}
  \label{fig:batching-models}
\end{figure}

\paragraph{From inter-token serving to intra-token batching.}
An LLM serving system consists of three planes. \textbf{Control} governs
request lifecycle state, admission, preemption, and scheduling decisions.
\textbf{Execution} dispatches batched layers and kernels over model weights on
the GPU. \textbf{Memory} allocates, translates, and reclaims KV cache and
auxiliary layer state. Built for standard LMs, existing inter-token serving
systems~\cite{yu2022orca,kwon2023efficient,zheng2024sglang,zhu2025nanoflow}
batch whole tokens in active \emph{slots} and coordinate these planes only at
token boundaries. Control updates state once per token, Execution runs a fixed
sequence of $L$ layers, and Memory allocates
predictable 1D KV blocks indexed solely by token position. With each token's compute and KV growth fixed before dispatch, these planes remain loosely coupled across token boundaries.

On mixed-depth LoopLMs, however, whole-token batching holds every slot until
the deepest token finishes before refilling freed slots. Early-exited slots
either idle or execute padded steps, wasting 7 of 24 \emph{slot-steps} in
\Cref{fig:batching-models}a~\cite{schuster2022confident,bae2025relaxed,schwethelm2026depthadaptive}.
Splitting requests by depth into separate batches avoids this idle time, yet
reloads the same loop-body weights once per group.
Since tokens at different loop steps share the same loop-body weights, recent
systems such as
loop-sglang~\cite{schwethelm2026depthadaptive,schwethelm2026loopsglang} and
vllm-rlt~\cite{lu2026exactloop,infermatrix2026vllmrlt} modify Execution to batch
individual loop steps across mixed-depth slots into \emph{waves}
(\Cref{fig:batching-models}b). Each wave shares one weight read across mixed-depth
slots~\cite{bae2025mixtureofrecursions} and refills exited slots to keep
slot-steps busy. However, batching steps in Execution alone leaves Control commits and 2D KV cache
uncoordinated (\Cref{sec:motiv}).

\section{Motivation}
\label{sec:motiv}

\begin{figure}[t]
  \centering
  \includegraphics[width=\columnwidth]{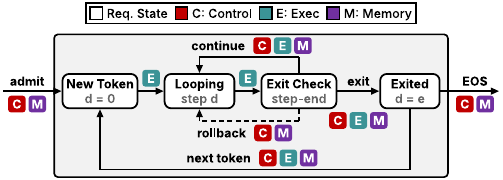}
  \caption{Per-slot request FSM (\Cref{sec:motiv-setting}). Rounded boxes show request states, while edges couple Control (\texttt{C}, red), Execution (\texttt{E}, green), and Memory (\texttt{M}, purple) actions.}
  \label{fig:slot-fsm}
\end{figure}

\subsection{Serving Characteristics of LoopLMs}
\label{sec:motiv-setting}

Adaptive-depth LoopLM serving follows \emph{per-step transitions} realized by a
\emph{shared three-plane mechanism} across diverse \emph{specific policies}
(\Cref{tab:general-vs-specific}) under two \emph{invariants}.

\paragraph{Per-step state transitions.}
Each loop step updates a request's next computation and 2D KV state. In Wave~2
of \Cref{fig:batching-models}b, $R_1$ exits at step~2, $R_2$ finishes step~2,
and $R_3$ finishes step~1. Once $R_1$ exits, its coda and LM head emit a token
and start its next token at step~1, while $R_2$ advances to step~3 and $R_3$
advances to step~2.

\paragraph{Shared serving mechanism.}
Compared to standard LM serving (\Cref{sec:background}), LoopLMs extend all
three planes at every \emph{step boundary}. First, beyond token-level admission
and EOS, Control commits per-step continuations, rollbacks, and slot refills
from exit checks and free KV cache. In Wave~2, it exits $R_1$ and advances
$R_2$ and $R_3$. Second, beyond a fixed $L$-layer pass, Execution packs
mixed-depth slots onto shared loop weights alongside non-loop layers. In
Wave~3, it packs $R_1$'s step~1 with $R_2$'s step~3 and $R_3$'s step~2. Third,
beyond 1D position indexing, Memory manages 2D KV cache indexed by token
position and loop step, $(\text{pos}, d)$. In Wave~3, it allocates step-3 KV
cache for $R_2$, step-2 for $R_3$, and step-1 for $R_1$'s new token. Under
per-loop policies, it also maps skipped steps $d > 2$ of $R_1$'s exited token
to its step-2 KV cache.

Unlike standard LM serving, these expanded planes cannot run
independently. \Cref{fig:slot-fsm} captures their coupling as a \emph{per-slot
finite-state machine} (FSM). Each box is a request state, while every step-boundary transition couples
Control (C), Execution (E), and Memory (M) actions. Thus, the three planes form a per-step dependency cycle. Control
needs Execution's exit-check outcomes and Memory's free KV cache to decide
continuations and admissions. Execution relies on Control to pack loop and
non-loop layers, and Memory allocates blocks for continued slots while freeing
exited slots only after coda completion. Under a full KV pool, evicting a slot
for $R_2$'s step~3 changes Wave~3's batch, while delaying $R_1$'s coda holds its
KV cache and blocks waiting requests. On a self-speculation miss or KV
preemption, \Cref{fig:slot-fsm}'s dashed \emph{rollback} edge reverts the
slot's step state (C) and discards uncommitted KV blocks (M).

\begin{table}[t]
  \centering
  \caption{Model- and mode-specific serving policies across the four evaluated LoopLMs (\Cref{sec:motiv-setting}). All four run per-request depth, per-step early exit, and self-speculation over the same per-step Control, Execution, and Memory mechanism.}
  \label{tab:general-vs-specific}
  \scriptsize
  \renewcommand{\arraystretch}{1.12}
  \setlength{\tabcolsep}{3.0pt}
  \setlength{\aboverulesep}{0pt}
  \setlength{\belowrulesep}{0pt}
  \begin{tabular}{@{}
      >{\raggedright\arraybackslash}m{0.68in}
      >{\raggedright\arraybackslash}m{0.85in}
      >{\raggedright\arraybackslash}m{0.78in}
      >{\raggedright\arraybackslash}m{0.77in}
    @{}}
    \toprule
    \rule{0pt}{2.4ex}\textbf{Model}
      & \rule{0pt}{2.4ex}\textcolor{tblctrl}{\textbf{Control}}\newline{\color{black!60}\fontsize{6.0}{6.8}\selectfont Policy / check}
      & \rule{0pt}{2.4ex}\textcolor{tblexec}{\textbf{Execution}}\newline{\color{black!60}\fontsize{6.0}{6.8}\selectfont Non-loop / body}
      & \rule{0pt}{2.4ex}\textcolor{tblmem}{\textbf{Memory}}\newline{\color{black!60}\fontsize{6.0}{6.8}\selectfont 2D KV / state} \\[3pt]
    \midrule
    \rule{0pt}{2.5ex}\textbf{Ouro}~\cite{zhu2026scaling}
      & \rule{0pt}{2.5ex}Gate, Tier, Spec$^\dagger$\newline{\color{black!60}\fontsize{6.0}{6.8}\selectfont light (linear)}
      & \rule{0pt}{2.5ex}LM head only\newline{\color{black!60}\fontsize{6.0}{6.8}\selectfont Dense (direct)}
      & \rule{0pt}{2.5ex}Per-loop (alias)\newline{\color{black!60}\fontsize{6.0}{6.8}\selectfont --} \\[2.5pt]
    \rowcolor{black!4}
    \rule{0pt}{2.5ex}\textbf{Huginn}~\cite{geiping2025scaling}
      & \rule{0pt}{2.5ex}KL, Tier, Spec$^\dagger$\newline{\color{black!60}\fontsize{6.0}{6.8}\selectfont heavy (coda)}
      & \rule{0pt}{2.5ex}2 + 2\newline{\color{black!60}\fontsize{6.0}{6.8}\selectfont Dense (adapter)}
      & \rule{0pt}{2.5ex}Ragged{\color{black!40}, Cyclic}\newline{\color{black!60}\fontsize{6.0}{6.8}\selectfont --} \\[2.5pt]
    \rule{0pt}{2.5ex}\textbf{Dory}~\cite{fishman2026dory}
      & \rule{0pt}{2.5ex}Entr.$^\dagger$, Tier, Spec\newline{\color{black!60}\fontsize{6.0}{6.8}\selectfont med (head)}
      & \rule{0pt}{2.5ex}8 + 8\newline{\color{black!60}\fontsize{6.0}{6.8}\selectfont Dense (residual)}
      & \rule{0pt}{2.5ex}Per-loop{\color{black!40}, Last}\newline{\color{black!60}\fontsize{6.0}{6.8}\selectfont SWA} \\[2.5pt]
    \rowcolor{black!4}
    \rule{0pt}{2.5ex}\textbf{Inkling~2}~\cite{thinkingmachines2026inkling}
      & \rule{0pt}{2.5ex}Entr.$^\dagger$, Tier$^\dagger$, Spec$^\dagger$\newline{\color{black!60}\fontsize{6.0}{6.8}\selectfont heavy (coda)}
      & \rule{0pt}{2.5ex}6 + 6\newline{\color{black!60}\fontsize{6.0}{6.8}\selectfont MoE (attn-res)}
      & \rule{0pt}{2.5ex}Per-loop (alias)\newline{\color{black!60}\fontsize{6.0}{6.8}\selectfont SWA, Conv} \\[3pt]
    \bottomrule
    \multicolumn{4}{@{}p{\columnwidth}@{}}{\fontsize{7.0}{7.7}\selectfont\color{black!75}\rule{0pt}{2.2ex}$^\dagger$Training-free (\Cref{sec:eval-setup}); {\color{black!45}grayed}: supported KV policy, not evaluated in \Cref{sec:eval}.} \\
  \end{tabular}
\end{table}

\paragraph{Specific policies.}
Across this shared step boundary, per-plane policies
vary widely (\Cref{tab:general-vs-specific}). Control's exit checks span Ouro's linear
gate to Huginn's and Inkling's full coda and LM-head passes. Execution spans an
LM head alone to deep preludes and codas that create \emph{non-loop weight
barriers}. Memory mixes per-loop, ragged, last-loop, cyclic, and sliding-window
attention (SWA) policies alongside stateful short convolutions. A general LoopLM
runtime must support all of them without model-specific rewrites.

\paragraph{Semantic invariants.}
A general LoopLM runtime must remain semantically transparent across model
policies without retraining, imposing two invariants at every step boundary.
Many models and serving policies require exact per-step exit and rollback
timing. Last-loop KV cache and short-convolution models overwrite per-token state in
place at every step, while per-request depth and self-speculation require
stopping or rolling back at an exact step boundary. \textbf{I1, exact per-step
state semantics,} requires halting loop execution and freezing state updates
immediately at step~$e$, independent of host timing or deferred emission. Relaxing \textbf{I1} via deferred
exits either prevents supporting such policies or forces extra state
copies and rollback logic to recover committed step-$e$ outputs and state.
\textbf{I2, model-defined
2D KV semantics,} requires every step's attention to read the exact 2D KV cache
defined by the model's policy. Per-loop and ragged policies alias later steps
$i > e$ to an exited token's step-$e$ KV cache, last-loop policies overwrite it
in place, and sliding-window layers discard out-of-window blocks. Enforcing \textbf{I1}--\textbf{I2} prevents deferring exit decisions or KV
allocation across steps, requiring each step's exit and KV decisions to take
effect before the next wave.

\subsection{Missing Abstraction in Existing Systems}
\label{sec:motiv-missing}

Inter-token LLM serving
systems~\cite{yu2022orca,kwon2023efficient,zheng2024sglang,zhu2025nanoflow}
treat each token as a black box (\Cref{fig:abstraction-shift}a). Since Control,
Execution, and Memory remain decoupled within a token (\Cref{sec:background}),
\emph{asynchronous overlap}~\cite{zhu2025nanoflow} hides control and memory
overhead by enqueuing iteration~$t{+}1$ ahead of iteration~$t$'s EOS check,
costing at most one discarded token on EOS. However, because these systems
cannot observe intra-token state, they cannot schedule per-step transitions
under \textbf{I1}--\textbf{I2} (\Cref{sec:motiv-setting}) and must pad adaptive
tokens up to $D_{\max}$.

LoopLM serving
systems~\cite{schwethelm2026depthadaptive,schwethelm2026loopsglang,lu2026exactloop,infermatrix2026vllmrlt}
lower only Execution to the step boundary by refilling slots each step
(\Cref{fig:batching-models}b), while leaving Control and Memory at the token
level. In Control,
loop-sglang~\cite{schwethelm2026depthadaptive,schwethelm2026loopsglang} and
vllm-rlt~\cite{infermatrix2026vllmrlt,lu2026exactloop} relax \textbf{I1} by
deferring exit decisions to step~$d{+}1$. However, executing one extra step per
token accumulates across generation and wastes 20--33\,\% of slot-steps at
$E[d]{=}2\text{--}4$, including 23.2\,\% on Ouro (\Cref{sec:eval-analysis}).
Conversely, enforcing exact \textbf{I1} over a token-level host path exposes
Python scheduling, CUDA event waits, and graph relaunch each step, stalling
the GPU every wave. Lowering Execution alone thus leaves the Control
bottleneck unresolved. In Memory, a 1D paged KV
allocator forces these systems to reserve $D_{\max}$ steps in advance or copy an
exited token's step-$e$ KV cache across skipped steps $d > e$ in HBM. Both
approaches waste HBM capacity or bandwidth and shrink effective batch size.

Decoupled planes also limit generality because existing runtimes embed narrow
model and policy assumptions into their code. For example, loop-sglang is
designed around Ouro's lightweight linear exit gate, LM-head-only non-loop
path, and uniform per-loop KV cache. Adding a model such as Inkling~2 Mini
breaks these assumptions because exit checks require a 6-layer coda alongside
per-loop sliding-window KV cache. Under those assumptions, loop-sglang's
Execution plane can no longer batch mixed-depth steps without modifying Control
for heavy coda-based entropy checks and Memory management for per-loop sliding-window
KV policies. Across $M$ architectures, $N$
adaptive-depth modes, and $K$ KV policies, such ad-hoc cross-plane patches
multiply into up to $M \times N \times K$ code paths. Closing these
performance and generality gaps requires shifting the serving abstraction from
the token to the step boundary to coordinate all three planes under
\textbf{I1}--\textbf{I2}.

\subsection{Call for an Intra-Token Abstraction}
\label{sec:motiv-opportunity}

Coordinating all three planes under \textbf{I1}--\textbf{I2} across models and
policies requires an explicit \emph{intra-token abstraction} at the loop-step
boundary (\Cref{fig:abstraction-shift}b) guided by three principles.

\paragraph{P1: Layered step boundary.}
Placed below inter-token serving and above standard GPU operators
(\Cref{fig:abstraction-shift}b)~\cite{dijkstra1968structure,levin1975hydra},
the abstraction encapsulates per-step transitions inside tokens. Above this
boundary, mature token-level serving systems retain queueing, prefix caching, streaming,
and EOS unchanged. Below it, models run standard compute and unmodified 1D
attention kernels such as FlashAttention-3~\cite{shah2024flashattention3} and
MoE operators without kernel forks.

\paragraph{P2: Declarative loop specification.}
Since all LoopLMs share the same per-slot step FSM (\Cref{sec:motiv-setting}),
the abstraction separates per-model policy from shared per-step mechanism.
Models declare layer topology, step
bounds, exit criteria, and 2D KV policies at load time over narrow three-plane
operations. Architectures ($M$), adaptive-depth modes ($N$), and KV policies
($K$) (\Cref{tab:general-vs-specific}) bind declaratively without modifying the
runtime core. This split reduces $M \times N \times K$ patches to additive
$M + N + K$ bindings (\Cref{sec:eval-analysis}).

\paragraph{P3: Unified Step State.}
In the per-slot FSM (\Cref{fig:slot-fsm}), every step-boundary edge couples
Control (C), Execution (E), and Memory (M) simultaneously. One compact
\emph{Step State} consolidates each slot's current step, next action, 2D KV
mapping, and commit status so all three planes coordinate on every transition.
On a \emph{continue} edge, C advances the slot to step~$d{+}1$, M allocates its 2D
KV block under \textbf{I2}, and E packs the slot into the next loop wave. On
\emph{exit} and \emph{next token} edges, C freezes step-$e$ state under
\textbf{I1} and refills the slot, E schedules coda, LM-head, and step-1 work,
and M aliases or trims $d > e$ KV cache while keeping in-flight blocks live
under \textbf{I2}. On a \emph{rollback} or preemption edge, C reverts the
slot cursor and M retires speculative or trimmed blocks under one wave epoch
before E schedules the reverted step. Splitting these transitions across
decoupled planes introduces cross-plane round trips and reclamation barriers or
leaves partial state that breaks \textbf{I1}--\textbf{I2}
(\Cref{sec:eval-analysis}). Thus, one unified transition over this state
executes each FSM edge jointly across C, E, and M under one epoch
(\Cref{sec:design-when,sec:design-wave,sec:design-kv}).

\subsection{Challenges in Abstraction Realization}
\label{sec:bg-assumptions}

\begin{figure}[t]
  \centering
  \includegraphics[width=\columnwidth]{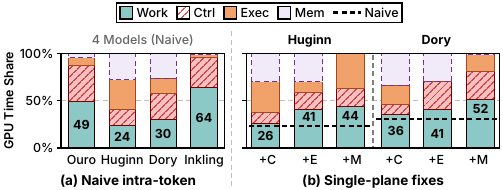}
  \caption{Coupled GPU bubbles on GSM8K~\cite{cobbe2021gsm8k} (\Cref{sec:motiv-gap}). (a)~Naive exact serving loses 36--76\,\% of GPU time across shifting bubbles. (b)~Single-plane fixes ($+$C/$+$E/$+$M) on Huginn and Dory shift stalls to other bubbles.}
  \label{fig:three-bubbles}
\end{figure}

While this intra-token abstraction provides a principled design, realizing it
naively sacrifices GPU utilization. Operating the Control,
Execution, and Memory planes together at every loop step under
\textbf{I1}--\textbf{I2} introduces three coupled challenges.

\paragraph{C1: Sub-millisecond synchronous control.}
Loop waves last hundreds of microseconds to a few milliseconds, yet every
boundary must synchronously commit exits, update 2D KV cache, and pack the next wave.
One-step-late overlap violates \textbf{I1}, and optimistic run-ahead with rollback
still wastes $1/(E[d]{+}1)$ of slot time and KV cache (20--33\,\% at
$E[d]{=}2\text{--}4$) and fails on in-place KV cache or short convolutions. Standard
Python host synchronization with per-step CUDA graph relaunch puts
$466$--$996\,\mu\text{s}$ on each wave's critical path, matching 8--69\,\% host
overhead on layered early-exit models~\cite{liu2025drex}, whereas GPU-only
control splits ownership from host admission and prefix caching. Without microsecond control, host stalls form a \emph{control bubble}.

\paragraph{C2: Dynamic per-step execution.}
Short waves need static CUDA graphs, yet per-step exits and admissions change
active operators every wave. At batch size~$B$, at least one slot exits per wave
with probability $1 - (1 - 1/E[d])^B$, reaching 99\,\% by $B{=}16$ at
$E[d]{=}4$. Thus, nearly every wave mixes loop steps, non-loop layers, exit
checks, and chunked prefill. Splitting non-loop layers into separate passes
serializes small-batch weight reloads. Holding exited slots without bound to form larger non-loop batches raises tail
latency~\cite{schwethelm2026depthadaptive} and leaves slots idle, while
capturing monolithic graphs per layer mix scales combinatorially. Padded or idle slots and serialized launches
waste GPU time in an \emph{execution bubble}.

\paragraph{C3: Dynamic 2D KV paging.}
Shared loop weights make KV capacity the ceiling on batch size~$B$, while
dynamic exits and rollbacks turn KV cache into an irregular $(\text{pos}, d)$ store.
Unmodified 1D attention must still read this store at full HBM bandwidth to
preserve portability across attention kernels such as
FlashAttention-3~\cite{shah2024flashattention3}. Pre-allocating $D_{\max}$ steps
wastes up to $D_{\max}/E[d]\times$ capacity. Block-granular 2D tables also fail
under \textbf{I2} because mixed-exit tokens in one block cannot alias or trim
without HBM copies or gaps, and rolled-back blocks cannot be freed until
in-flight waves finish. Wasted capacity fills the KV pool early, which caps
batch size and triggers recomputation stalls in a \emph{memory bubble}.

\label{sec:motiv-gap}
\Cref{fig:three-bubbles} quantifies these bubbles via direct GPU wall-clock
accounting on GSM8K~\cite{cobbe2021gsm8k} (\Cref{sec:eval-ablation}). A naive
exact step-batching baseline on the same vLLM base pairs mixed-depth refill
with Python host synchronization, separate prefill and exit-holding coda passes,
and full-$D_{\max}$ KV pre-allocation. Across all four models, this baseline loses 36--76\,\% of GPU
time (\Cref{fig:three-bubbles}a). Across architectures, no single bottleneck
dominates. Control stalls dominate on short-wave Ouro and
Inkling, execution and memory stalls jointly dominate on 32-step coda-heavy Huginn,
and control and memory stalls dominate on four-step Dory.

Just as the three planes are structurally coupled at every step boundary
(\Cref{sec:motiv-setting,sec:motiv-opportunity}), \Cref{fig:three-bubbles}b
shows that their performance bubbles are coupled in the same way. Removing host
wait ($+$C) saturates KV cache or coda passes, while reclaiming KV cache ($+$M) exposes
control and execution stalls, capping single-plane fixes at 1.10--1.86$\times$
on Huginn and 1.18--1.71$\times$ on Dory. Eliminating these bubbles requires
coordinating all three planes around one unified step transition. Combining all
three mechanisms raises active-kernel GPU time 3.24$\times$ and 2.94$\times$ and
reduces P99 TPOT 4.7--5.1$\times$ (\Cref{sec:eval-ablation}). The unified pass
enforces \textbf{I1}--\textbf{I2} under 0.9\,\% overhead and limits tail latency
under KV pressure (\Cref{sec:eval-analysis}).

\section{\sys Design}
\label{sec:design}

\begin{figure}[t]
  \centering
  \includegraphics[width=\columnwidth]{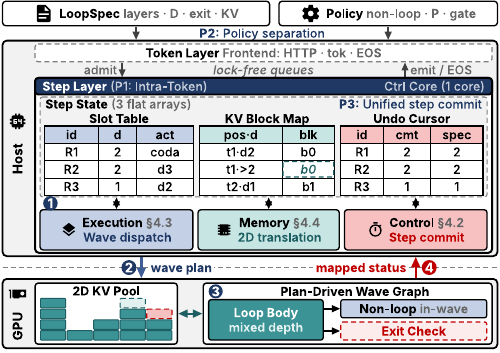}
  \caption{\sys architecture realizing \textbf{P1}--\textbf{P3} (\Cref{sec:design-def}). One host \emph{Step Layer} coordinates Control, Execution, and Memory in one pass over a unified \emph{Step State}~(\ding{172}), publishes a compact wave plan~(\ding{173}) to plan-driven GPU wave graphs~(\ding{174}), and receives mapped step status~(\ding{175}).}
  \label{fig:overview}
\end{figure}

\sys realizes \Cref{sec:motiv-opportunity}'s three principles without the three
coupled bubbles (\Cref{fig:overview}). \Cref{sec:design-def} defines the
host-owned \emph{Step Layer} below an unchanged \emph{Token Layer}
(\textbf{P1}), declarative \emph{loop specifications} (\textbf{P2}),
and one unified \emph{Step State} updated via eight operations
(\textbf{P3}). \Cref{sec:design-when,sec:design-wave,sec:design-kv}
detail host control, bucketed wave dispatch, and 2D KV translation, and
\Cref{sec:design-selfconfig} composes all depth modes under
\textbf{I1}--\textbf{I2}.

\subsection{Step Layer Abstraction}
\label{sec:design-def}

\begin{table}[t]
  \centering
  \caption{The \emph{Step Layer} interface (\Cref{sec:design-def}). Models declare four load-time policy fields, and the host Control Core enforces \textbf{I1}--\textbf{I2} jointly via six typed state transitions and two wave-dispatch operations over the unified Step State.}
  \label{tab:step-interface}
  \scriptsize
  \renewcommand{\arraystretch}{1.14}
  \setlength{\tabcolsep}{3.0pt}
  \setlength{\aboverulesep}{0pt}
  \setlength{\belowrulesep}{0pt}
  \begin{tabular}{@{}
      >{\raggedright\arraybackslash}p{1.05in}
      >{\raggedright\arraybackslash}p{2.20in}
    @{}}
    \toprule
    \rule[-1.0ex]{0pt}{3.4ex}\textbf{Interface Element} & \textbf{Typed Contract / State Mutated} \\
    \midrule
    \rowcolor{tblsub}
    \multicolumn{2}{@{}l@{}}{\rule[-0.7ex]{0pt}{2.8ex}\scriptsize\textbf{\textsc{Loop Specification}} \emph{(Declared Once at Load Time)}} \\
    \textbf{Layer topology} & Prelude, loop body, coda, residual connections, and layer costs \\
    \textbf{Step bounds}    & $D_{\max}$, eligible exit steps, and per-request tiers \\
    \textbf{Exit criterion} & Gate, KL, entropy, or fixed depth (plus draft steps) \\
    \textbf{KV policy}      & Per-loop, ragged, last-loop, cyclic, SWA (plus short-conv) \\[2pt]
    \midrule
    \rowcolor{tblgen}
    \multicolumn{2}{@{}l@{}}{\rule[-0.7ex]{0pt}{2.8ex}\scriptsize\textbf{\textsc{Step Layer Guarantees}} \emph{(Host-Owned Step Layer)}} \\
    \textbf{Invariants}     & Exact exit \& rollback (\textbf{I1}), 2D KV (\textbf{I2}), unified per-step commit \\
    \textbf{Token boundary} & Preserves Token Layer, waking only on token emit or EOS \\[2pt]
    \midrule
    \rowcolor{tblsub}
    \multicolumn{2}{@{}l@{}}{\rule[-0.7ex]{0pt}{2.8ex}\scriptsize\textbf{\textsc{Per-Step Operations}} \emph{(Control Core Single-Writer Pass, \Cref{alg:step-commit})}} \\
    \texttt{commit(s, st)}  & Advance/emit/EOS slot $s$ from status $\text{st}$ {\color{black!60}[Slot, Undo]} \\
    \rowcolor{black!4}
    \texttt{rollback(s, d\_c)} & $O(1)$ undo of slot $s$ to committed $d_c$ {\color{black!60}[Slot, Undo]} \\
    \texttt{fund(s, pos, d)} & On-demand 2D block alloc for $(s, \text{pos}, d)$ {\color{black!60}[KV Map]} \\
    \rowcolor{black!4}
    \texttt{alias(s, pos, e)} & Zero-copy map $d > e \to (s, \text{pos}, e)$ {\color{black!60}[KV Map]} \\
    \texttt{trim(v, n)}     & Evict $n$ tail 2D blocks of victim $v$ {\color{black!60}[KV Map, Retire]} \\
    \rowcolor{black!4}
    \texttt{retire(b, w)}   & Defer free of block $b$ past wave epoch $w$ {\color{black!60}[Retire]} \\
    \texttt{pack(S)}        & \emph{Wave:} group mixed steps \& prefills {\color{black!60}[Wave Plan]} \\
    \rowcolor{black!4}
    \texttt{dispatch(}$\pi$\texttt{, w)} & \emph{Wave:} publish plan $\pi$, enqueue graph $w$ {\color{black!60}[GPU Stream]} \\[2pt]
    \bottomrule
  \end{tabular}
\end{table}

The \emph{Step Layer} interface (\Cref{tab:step-interface}) inserts a
thin layer between token-level serving and GPU execution. Above it, the
\emph{Token Layer} exchanges only token-level request admission, emission, and
EOS events, keeping queueing, streaming, and prefix lookup unchanged because
intra-token steps never change request-level APIs. Below it, plan-driven GPU
wave graphs execute packed wave plans and return step status with no
scheduling branches. Between them, the Step Layer advances
\Cref{fig:slot-fsm}'s FSM jointly over one single-writer, host-owned
\emph{Step State} under \textbf{I1}--\textbf{I2} via six state transitions and
two dispatch ops.

\paragraph{Step State and core operations.}
The host owns three flat arrays sized to active slots~$B$ and publishes
read-only wave plans and 2D Block Table updates to GPU memory
(\Cref{fig:overview}).
\begin{itemize}[leftmargin=*]
  \item \textbf{Slot Table ($S$):} request ID, FSM state and step~$d$, and
    next action across loop, non-loop, prefill, or refill
    (\Cref{sec:design-wave}).
  \item \textbf{KV Block Map ($M$):} physical blocks, per-step
    \emph{block-map cursors}, and exit aliases backing the 2D Block Table
    (\Cref{sec:design-kv}).
  \item \textbf{Undo Cursor ($U$):} committed and speculative step pointers for
    $O(1)$ rollback (\Cref{sec:design-kv,sec:design-selfconfig}).
\end{itemize}
Together with a host \emph{Retire Ring} ($R$) for deferred block freeing, these
arrays capture all mutable per-step control and 2D KV state. Every FSM edge in
\Cref{fig:slot-fsm} and every 2D KV lifecycle event maps to
\Cref{tab:step-interface}'s six state transitions and two dispatch operations,
which execute in one unified $O(B)$ pass (\Cref{alg:step-commit}) to enforce
\textbf{I1}--\textbf{I2}. New depth modes compose over these same eight
operations by binding different guards without adding new primitives.

\paragraph{Walkthrough of step transition.}
\Cref{fig:overview} traces Wave~2's step boundary across three active slots.
Once the GPU posts mapped status~(\ding{175}), the Control Core updates
$(S, M, U)$ in one unified pass~(\ding{172}) via \Cref{alg:step-commit}. Since
$R_1$ exits at step~2, \texttt{commit} freezes step~2 under \textbf{I1} and
schedules its coda, while \texttt{alias} points $t_1$'s steps $d{>}2$ to
block~$b_0$ under \textbf{I2} without HBM copies. For continuing slots $R_2$
and $R_3$, \texttt{commit} advances cursors to steps~3 and~2 while
\texttt{fund} allocates physical blocks such as~$b_1$ on demand, or
\texttt{trim} and \texttt{retire} reclaim victim tail blocks under KV pressure.
On a speculative miss, \texttt{rollback} instead resets~$U$ in $O(1)$. Finally,
\texttt{pack} groups $R_1$'s coda with $R_2$ and $R_3$'s loop steps, and
\texttt{dispatch} publishes one wave plan~(\ding{173}) to a plan-driven wave
graph~(\ding{174}). The Token Layer remains idle until $R_1$'s coda emits a
token.

\begin{figure}[t]
  \centering
  \definecolor{piebg}{HTML}{F5F6F8}
  \definecolor{pieapi}{HTML}{0033B3}
  \definecolor{piecmt}{HTML}{4A6355}
  \definecolor{pienum}{HTML}{6E7781}
  \definecolor{pieink}{HTML}{1F2328}
  \definecolor{piestr}{HTML}{7A3E00}
  \lstdefinestyle{pieapi}{%
    basicstyle=\fontsize{7.0}{8.6}\selectfont\ttfamily\color{pieink},
    backgroundcolor=\color{piebg},
    frame=single,
    framerule=0pt,
    framesep=3.5pt,
    xleftmargin=16pt,
    framexleftmargin=12pt,
    xrightmargin=3pt,
    framexrightmargin=3pt,
    aboveskip=1pt,
    belowskip=2pt,
    columns=fixed,
    basewidth=0.50em,
    keepspaces=true,
    showstringspaces=false,
    numbers=left,
    numberstyle=\fontsize{6.2}{8.6}\selectfont\sffamily\color{pienum},
    numbersep=5pt,
    commentstyle=\color{piecmt},
    morecomment=[l]{\#},
    stringstyle=\color{piestr},
    morestring=[b]",
    escapeinside={(*@}{@*)},
    emph={loopserve,bind,LoopSpec,Prelude,Body,Coda,LMHead,KL,KV2D,ADAPTER,CODA,RAGGED,EXIT_STEP},
    emphstyle=\bfseries\color{pieapi},
  }
\begin{lstlisting}[style=pieapi]
# Register model topology and serving policies (Huginn-0125)
loopserve.bind(LoopSpec(
  topology=(Prelude(2), Body(4, ADAPTER), Coda(2), LMHead),
  bounds  =(d_max=32, exit_steps=1..32),
  exit    =KL(tau=5e-4, at=CODA),
  kv      =KV2D(store=RAGGED, alias=EXIT_STEP, rollback=True),
))
\end{lstlisting}
  \caption{Declarative \emph{LoopSpec} API for Huginn-0125 (\Cref{sec:design-def}). Models register four policy fields once at load time, and \sys validates operation compatibility and configures wave dispatch and 2D KV translation automatically.}
  \label{fig:loop-spec}
\end{figure}

\begin{algorithm}[t!]
  \caption{Unified Per-Step Transition on Control Core}
  \label{alg:step-commit}
  \footnotesize
  \begin{algorithmic}[1]
    \State \textbf{Input:} Step status $\text{St}_w$ (wave $w$); Step State $(S, M, U, R)$
    \State Reclaim blocks in $R$ with $\text{epoch} \le w$ \Comment{epoch \texttt{retire}}
    \ForAll{active slots $s \in S$ with $\text{st} \gets \text{St}_w[s]$} \Comment{$O(B)$ FSM pass}
      \If{$\text{st}.\text{eos}$} \texttt{commit}$(s, \text{st})$; \texttt{retire}$(M[s], w)$ \Comment{\textsc{Coda}$\to$\textsc{Done}}
      \ElsIf{$\text{st}.\text{mismatch}$} \texttt{rollback}$(s, U[s].\text{committed})$ \Comment{\textbf{I1} $O(1)$}
      \ElsIf{$\text{st}.\text{exit}(e)$} \texttt{commit}$(s, \text{st})$; \texttt{alias}$(s, \text{pos}_s, e)$ \Comment{$\to$\textsc{Coda}}
      \Else~\texttt{commit}$(s, \text{st})$ \Comment{\textsc{Loop}$(d_s{+}1)$ / next tok}
      \EndIf
      \If{$s$ needs KV at $(\text{pos}_s, d_s)$}
        \If{free blocks $> 0$} \texttt{fund}$(s, \text{pos}_s, d_s)$
        \Else~pick victim $v$; $b \gets \texttt{trim}(v, n)$; \texttt{retire}$(b, w)$; defer $s$
        \EndIf
      \EndIf
    \EndFor
    \State $\pi_{w+1} \gets \texttt{pack}(S)$; \texttt{dispatch}$(\pi_{w+1}, w{+}1)$ \Comment{admit/refill + enqueue}
    \State \textbf{if} fast-continue eligible \textbf{then} pre-post $\pi_{w+2}$ \& enqueue $w{+}2$
  \end{algorithmic}
\end{algorithm}

\paragraph{Declarative LoopSpec and abstraction boundary.}
Model and mode diversity binds once at load time through
\Cref{tab:step-interface}'s four-field \emph{loop specification} (LoopSpec),
keeping all eight operations model-agnostic. \Cref{fig:loop-spec} shows the
declarative binding for Huginn-0125 across layer topology (\texttt{topology}),
step bounds (\texttt{bounds}), exit criterion (\texttt{exit}), and 2D KV policy
(\texttt{kv}). At load time, \sys derives per-step KV write sets, validates
compatible operations such as \texttt{rollback} and \texttt{trim}, and computes
reclamation epochs and cohort period~$P$ from non-loop cost and $D_{\max}$
(\Cref{sec:impl}). For example, load-time validation disables \texttt{rollback}
and self-speculation on in-place KV policies and falls back to recompute on
stateful convolution or attention-residual~\cite{kimi2026attnres} buffers. New
exit criteria run in-wave and post an exit bit to the Control Core,
while new KV policies declare per-step write, alias, and overwrite rules over
the same 2D Block Table and memory ops. Both bind declaratively with zero core
C++ changes, and only a new stateful layer class registers once as a Step State
primitive (\Cref{sec:eval-analysis}).

\subsection{Single-Writer Host Control}
\label{sec:design-when}

\begin{figure}[t]
  \centering
  \includegraphics[width=\columnwidth]{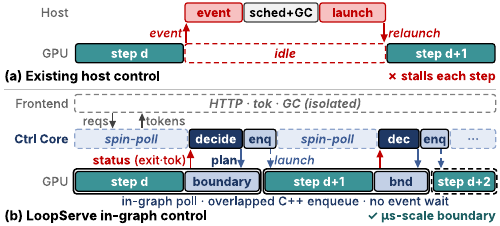}
  \caption{Synchronous step commit (\Cref{sec:design-when}). (a)~Python host control, as in loop-sglang, stalls on CUDA events, scheduler jitter, and relaunch. (b)~\sys uses a dedicated Control Core, an in-graph boundary kernel, and overlapped C++ enqueue.}
  \label{fig:control-path}
\end{figure}

Without \Cref{sec:design-def}'s host-owned Step Layer, enforcing \texttt{commit}
and \texttt{rollback} every step creates \textbf{C1}'s control bubble of
466--996\,$\mu\text{s}$ from Python scheduler jitter, CUDA events, and graph
relaunch (\Cref{fig:control-path}a). Splitting
dependent updates across CPU cores adds handoffs, while GPU-side
schedulers~\cite{liu2025drex,da2026vskipper} cannot own host slot admission or
the global prefix-cache KV allocator without PCIe synchronization round trips. Instead, \sys assigns the Step State to one dedicated host \emph{Control Core}
over GPU-mapped pinned memory (\Cref{fig:control-path}b), keeping its few
kilobytes L1-resident for a lock-free $O(B)$ pass. When idle, it polls with \texttt{PAUSE}
instructions to avoid OS wake jitter. Lock-free queues pass admitted requests and
committed token IDs between Token-Layer frontend threads and the Control Core,
isolating it from HTTP, tokenization, and GC.

\paragraph{Single-round-trip boundary protocol.}
Single-core ownership fuses cross-plane updates into one host--GPU round trip
per step. Each
wave graph embeds a lightweight boundary kernel~\cite{ng2023paella} linked to
the Control Core through a monotonic sequence-numbered mailbox and a 16-entry
plan ring in pinned host memory under release/acquire ordering. Active slots
post compact status messages covering exit outcomes, prompt-chunk progress
(\Cref{sec:design-wave}), and sampled tokens or EOS. From this status, one
lock-free $O(B)$ pass (\Cref{alg:step-commit}) commits FSM transitions and 2D
KV allocations and aliases. It writes one
\emph{wave plan} carrying packed descriptors, 2D block indices,
exit-step aliases $(\text{slot}, \text{pos}, e)$ (\Cref{sec:design-kv}), and
graph-variant flags (\Cref{sec:design-wave}), then enqueues the next wave graph
via a non-blocking native launch on the same CUDA stream. Host enqueue overlaps
with the boundary kernel applying the plan into device tables in place. One CPU core per GPU keeps Step Layer overhead below $0.9\,\%$ across all four
models (\Cref{fig:placement-scale}) at 18--24\,$\mu\text{s}$ host latency up to 256 slots.

\paragraph{Fast-continue bypass.}
When no KV allocation, admission, or cohort boundary is due, the Control Core
pre-posts a \emph{fast-continue} plan and graph. For $P{=}1$, the GPU accepts
it on zero-exit waves. For $P{>}1$, non-cohort waves append exits to a device
journal (\Cref{sec:design-wave}) and mask exited slots while the host stays the sole Step State writer,
committing updates at the next allocation or boundary under \textbf{I1}--\textbf{I2}.

\subsection{Plan-Driven Bucketed Waves}
\label{sec:design-wave}

\begin{figure}[t]
  \centering
  \includegraphics[width=\columnwidth]{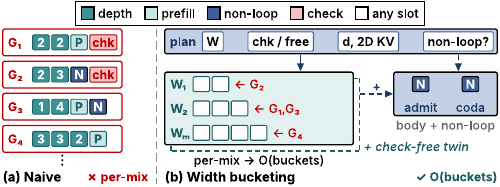}
  \caption{Plan-driven bucketed wave-graph capture (\Cref{sec:design-wave}). (a)~Naive capture scales combinatorially across layer and branch mixes. (b)~Width bucketing maps $G_1$--$G_4$ onto $O(\text{buckets})$ graphs with non-loop and check-free variants.}
  \label{fig:wave-bucketing}
\end{figure}

To eliminate \textbf{C2}'s execution bubble, the Step Layer moves per-step
control state and 2D KV mappings onto the host (\Cref{sec:design-def}) so GPU
graphs do not track which loop step each slot executes. As a result, one
step-agnostic \emph{wave} batches mixed-depth slots onto shared loop weights. Naively capturing monolithic static graphs per wave
scales combinatorially across loop, non-loop, prefill, and exit-check mixes
(\Cref{fig:wave-bucketing}a). Once step indices, depth bounds, and KV mappings
move into the wave plan, a wave's GEMM shapes depend only on packed
tokens, while attention resolves step differences through 2D Block Table
indirection. \sys uses \emph{plan-driven bucketed wave dispatch}
(\Cref{fig:wave-bucketing}b) along three LoopSpec axes so graph count
scales linearly with width buckets. 

Unlike vLLM's fixed-layer batch buckets,
each \sys bucket serves arbitrary mixes of loop steps, non-loop layers, and
exit checks. First, \emph{width bucketing} captures one step-agnostic graph per
packed-width bucket. Second, \emph{non-loop layer placement} embeds prelude and
coda layers in wave or separate graphs based on non-loop cost, exit criteria,
and speculation mode. Third, binary \emph{graph-variant flags} select optional
coda, first-step, or exit-check variants to skip unneeded weight reads.
Eligible slots run exit checks in-wave, whereas waves without eligible exits
launch check-free variants. Within captured waves, \emph{device-side query
clamping} assigns zero-length spans to padded entries so under-filled graphs
waste zero KV reads (\Cref{sec:impl}). Across $B \le 256$, \sys captures 35 width buckets (in 1-, 2-, 4-, and 8-slot
steps) with 2--4 variants each, and uses the
fine-grained buckets to trim remaining GEMM padding on small tail and coda
waves.

\paragraph{Mixed-depth packing and chunked prefill.}
Over these graphs, \texttt{pack} batches active loop steps with chunked prefills
onto shared weights and selects prelude or coda variants. This batch shares one weight read,
and \texttt{pack} refills freed slots on the next
step~\cite{fung2007dynamic,gao2018batchmaker}. Chunked prefills run alongside decode waves, and each prompt's final token
enters decode right after its final chunk without queueing behind other
prefills.

\paragraph{Non-loop placement and cohort batching.}
Embedding non-loop layers in wave graphs removes separate dispatch
barriers~\cite{agrawal2024sarathi} and reuses LM-head logits from in-wave exit
checks for sampling. To avoid reloading non-loop weights for a single exited
slot each wave, \sys sets a small load-time \emph{cohort period}~$P$ from
non-loop weight cost and maximum depth~$D_{\max}$. Larger~$P$ reduces non-loop
reloads to $1/P$ at the cost of $(P{-}1)/2$ waiting steps and held KV cache. \sys
selects $P{=}4$ on 32-step Huginn (+16\,\% throughput over $P{=}1$) and $P{=}1$ on 4-step
Dory, avoiding up to 25\,\% loss at larger~$P$ (\Cref{sec:eval-ablation}).
Freezing exited slots immediately under \textbf{I1} lets \sys batch prelude
admission and coda sampling every $P$-th wave while decode and per-step exit
checks continue uninterrupted. When $P{=}1$, in-wave non-loop layers exclude inactive slots via query clamping,
and a CUDA conditional node skips LM-head sampling on zero-exit waves.
When $P{>}1$, non-cohort waves append exits to the device journal until the
cohort boundary, which launches the smallest coda-sample bucket covering those
exits.

\subsection{On-Demand 2D KV Translation}
\label{sec:design-kv}

\begin{figure}[t]
  \centering
  \includegraphics[width=\columnwidth]{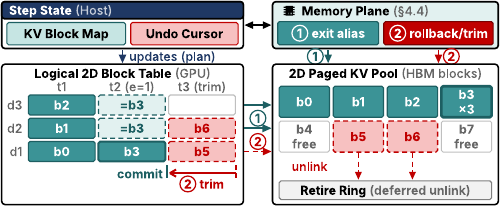}
  \caption{On-demand 2D address translation (\Cref{sec:design-kv}). Each tile shows the physical block holding that entry. \ding{172}~Aliases exited steps onto \texttt{b3} ($\times 3$). \ding{173}~Trims victim tails in $O(1)$ and retires \texttt{b5--b6}, keeping rolled-back blocks mapped.}
  \label{fig:2d-kv}
\end{figure}

To eliminate \textbf{C3}'s memory bubble, \sys realizes \Cref{fig:slot-fsm}'s
Memory (\texttt{M}) transitions via \Cref{tab:step-interface}'s \texttt{fund},
\texttt{alias}, \texttt{rollback}, \texttt{trim}, and \texttt{retire} ops
under \textbf{I2} without HBM copies or reclamation barriers
(\Cref{fig:2d-kv}). It extends vLLM's 1D paging~\cite{kwon2023efficient} with
sub-block indirection, reference-counted aliasing, and epoch reclamation.
A per-slot \emph{Logical 2D Block Table} in GPU memory maps to 16-token
physical blocks in one \emph{2D Paged KV Pool}.
The host's KV Block Map tracks 16$\times$ fewer blocks than 1-token paging and
pushes incremental updates via the wave plan. Each 2D Block Table $(\text{pos}, d)$ entry stores a 1-token physical
page index $(\text{block\_id}\times 16 + \text{offset})$, letting unmodified
FA3 run in \emph{page-size-1} mode across \emph{per-loop}, \emph{ragged},
\emph{last-loop}, and sliding-window layers, while short convolutions keep
per-slot snapshots (\Cref{sec:impl}). For prefix caching, prefill stores each 16-token prompt chunk in aligned
16-token physical blocks per step so one Token-Layer prefix hash hit reuses all
$D_{\max}$ steps.
Decode packs $(\text{pos}, d)$ writes sequentially past the prefilled prompt into
16-token blocks via monotonic per-step cursors, or one shared cursor for ragged
policies. Since decode blocks fill in token order, tail \texttt{trim} resets
cursors to a physical-block boundary and retires whole blocks in $O(1)$ without
modifying prompt prefixes.

\paragraph{Zero-copy exit aliasing.}
Under per-loop or ragged policies~\cite{mishra2026enabling}, \emph{zero-copy
exit aliasing}~(\ding{172}) replaces HBM copies (\Cref{fig:2d-kv}). Since the
Step State commits exact exit step~$e$ before the next wave, an exit at step~1
emits one alias triple $(\text{slot}, \text{pos}, 1)$ mapping
$(\text{pos}, d > 1)$ to $b_3$. Deferred-exit runtimes launch step~$e{+}1$
before committing~$e$ and rely on pre-allocation or HBM copies. A physical block is freed once when
its last live token retires or is evicted. At 4~bytes per entry, the 2D table
takes 16--128\,MB ($<0.2\,\%$ of 80\,GB) at 4\,K context and 0.1--1.7\,\% of 60\,GiB KV cache
at 32\,K with constant 7.3--8.9\,$\mu$s appends. FA3 page-size-1 matches
page-size-16 within 1.6\,\% with scattered pages at 2--4\,K and 1.1--3.9\,\% at 16--32\,K.
Across 1.6\,M GSM8K exit tokens (\Cref{fig:plane-deepdive}b), 16-token
allocation adds 14--46\,pp full-$D_{\max}$ fragmentation, while copy-on-exit
loses 2D KV savings and copies up to 636\,MB per request.

\paragraph{Speculative rollback.}
Under per-loop or ragged KV cache, speculative steps write separate KV blocks
without modifying committed entries. The Control Core resets the
\emph{Undo Cursor} to cancel rejected drafts in $O(1)$~(\Cref{fig:2d-kv}, \ding{173}). Discarded blocks remain mapped for reuse, while short-convolution layers restore
pre-write snapshots. In-place KV policies overwrite committed entries and disable \texttt{rollback}.

\paragraph{Preemption, epoch reclamation, and replay.}
Under KV pressure, \sys picks the newest-first victim, retains its committed
prefix, and trims tail 2D blocks in $O(1)$~(\Cref{fig:2d-kv}, \ding{173}). The \emph{Retire Ring}
uses wave-keyed \emph{epoch-based reclamation}, holding unlinked blocks
$b_5$--$b_6$ until in-flight waves finish. On re-admission, victims recompute trimmed tail tokens as parallel prefill chunks
and replay recorded exit steps $1 \dots e$ with aliases for steps $d > e$, preserving
exit-step consistency under \textbf{I1} despite floating-point drift.

\subsection{Composing Adaptive-Depth Modes}
\label{sec:design-selfconfig}

All three adaptive-depth modes reuse \Cref{fig:slot-fsm} by binding different
guards to \texttt{exit} and \texttt{rollback}, composing
\Cref{tab:step-interface}'s ops with zero model-specific scheduler branches or
custom kernels (\Cref{sec:eval-analysis}). Load-time compatibility checks
(\Cref{sec:design-def}) guard illegal combinations automatically.

\paragraph{(1) Per-request depth.}
Slot admission records target depth~$d_r$ in the Slot Table,
\texttt{pack}/\texttt{dispatch} mix loop steps in one weight read, and
\texttt{fund} allocates KV blocks for $d_r$ steps. Cohort period~$P$ batches
non-loop passes across tiers.

\paragraph{(2) Per-step early exit.}
An in-wave exit check posts exit bits via the boundary protocol. One unified $O(B)$
pass invokes \texttt{commit}, installs zero-copy step-$e$ \texttt{alias}
entries, schedules non-loop layers under~$P$, and refills exited slots.

\paragraph{(3) Self-speculative decoding.}
A \emph{parent} token reads a tentative output at shallow depth
$T_d < D_{\max}$, and \texttt{pack} runs its step-1 \emph{child} draft
alongside full-depth verification on shared weights. This mechanism supports
both \emph{wavefront} drafting, which pipelines a child draft against its
parent's remaining steps, and multi-query \emph{chunk} drafting, which verifies
a bounded draft window together. On mismatch, the next boundary
invokes \texttt{commit} on accepted tokens and $O(1)$ \texttt{rollback} on
rejected slots~\cite{nightingale2005speculator,jefferson1985virtual}. This boundary transition preserves exact greedy outputs under the model's policy,
and can extend to stochastic decoding via standard rejection sampling. A lightweight Roofline model minimizes expected wave time per accepted token
from batch size, KV headroom, and acceptance rate, adapting across wavefront,
chunk, and non-speculative waves as load grows (\Cref{sec:eval-e2e}).

\section{Implementation}
\label{sec:impl}

\begin{figure*}[t]
  \centering
  \includegraphics[width=\textwidth]{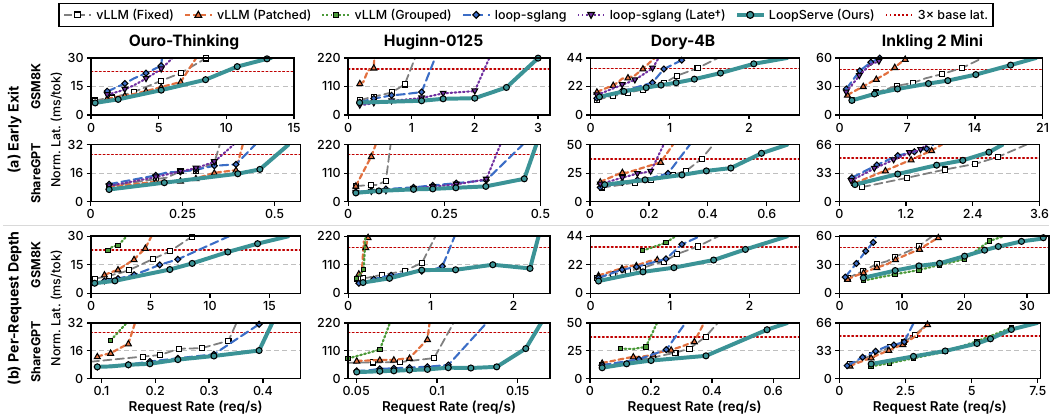}
  \caption{End-to-end adaptive-depth latency vs.\ request rate on GSM8K and ShareGPT across (a)~early exit and (b)~per-request depth (\Cref{sec:eval-e2e}). Dotted lines mark the $3\times$ low-load latency threshold of fixed-depth vLLM.}
  \label{fig:e2e-adaptive}
\end{figure*}

We implement \sys on vLLM~v0.17.0 (V1)~\cite{kwon2023efficient} as a single
shared Step Layer in 13.7\,K lines of C++/CUDA and 5.9\,K lines of Python.
A native C++ Control Core on one CPU core per GPU
drives a plan-driven CUDA-graph backend. The allocation-free core
implements \Cref{tab:step-interface} with zero model-specific branches over 256 slots,
extensible to 512 (\Cref{sec:eval-analysis}). A 16-entry plan ring and a single-thread-block
(CTA) GPU boundary kernel synchronize host and device under release/acquire
ordering.
Capturing all 70--140 bucketed CUDA graphs (\Cref{sec:design-wave}) takes 7--41\,s
and 0.9--3.1\,GiB once at startup. To keep
FA3~\cite{shah2024flashattention3} unmodified, we apply cumulative
query-length clamping to padded entries, while sparse MoE layers assign a
sentinel expert ID to skip unused expert weights. At load time, \sys validates policy compatibility and configures 2D KV indexing
for each model's evaluated KV policy (\Cref{tab:general-vs-specific}), along
with sliding-window block release on commit and per-slot
short-convolution snapshots.
Our prototype targets single-GPU serving. To assess multi-GPU scaling, H100
TP=1--4 microbenchmarks measure 4--16\,KB wave-plan fan-out flat at
10.7--15.7\,$\mu$s over pinned memory, or 31.6--36.4\,$\mu$s over NCCL. Against
measured 24-layer TP=4 waves with AllReduce across $H{=}2048$--8192, step
control remains 0.32--0.70\,\% pinned and under 1.1\,\% over NCCL. 
On larger TP=4 models, longer waves shrink \textbf{C1} while heavier weights
should amplify \textbf{C3}'s 2D KV savings and \textbf{C2}'s non-loop placement.

\section{Evaluation}
\label{sec:eval}


\subsection{Experimental Setup}
\label{sec:eval-setup}

\paragraph{Testbed and models.}
We run on H100 80\,GB GPUs and Xeon~8480+ CPUs across the four publicly
available LoopLM families (\Cref{tab:general-vs-specific}) with CUDA~12.8, PyTorch~2.10,
Triton~3.6, FA3~\cite{shah2024flashattention3}, and vLLM~v0.17.0 (V1).
Inkling uses its sole public variable-loop checkpoint \texttt{TML-d24-varloop-research} at
$D_{\max}{=}5$. Early exit uses published thresholds on Ouro
($q{=}0.5$)~\cite{zhu2026scaling} and Huginn
($\tau{=}5{\times}10^{-4}$)~\cite{geiping2025scaling}. Dory ($\tau{=}0.714$) and
Inkling ($\tau{=}0.5$) use 100-prompt GSM8K entropy thresholds within
0.2--1.6\,pp of fixed depth under identical criteria.

\paragraph{Workloads and baselines.}
We run open-loop Poisson GSM8K~\cite{cobbe2021gsm8k} and
ShareGPT~\cite{sharegpt2023} traces under equal KV budgets of 62.9\,GB on dense
models and 54.7\,GB on Inkling~2 Mini across all modes. Per-request depth draws
uniform tiers from $\{1,2,3,4\}$ on Ouro, $\{4,8,16,32\}$ on Huginn,
$\{1,2,4\}$ on Dory, and $\{1,3,5\}$ on Inkling. Each rate runs 500--1,319 requests after warmup at 2.4\,\% median CV ($<5\,\%$ max).

We compare against two baseline systems.\footnote{We omit
vllm-rlt~v0.2.0~\cite{infermatrix2026vllmrlt} (Python prototype, 298--373\,tok/s, $<0.08\times$ \sys), and we model closed-source 1D-KV GPU control~\cite{liu2025drex} as $G$ (\Cref{sec:eval-analysis}).}
\textbf{vLLM}~\cite{kwon2023efficient} runs v0.17.0 on dense models and
upstream-supported v0.34.0rc1 on Inkling~2 Mini~\cite{vllm2026inkling}, keeping
its scheduler, CUDA graphs, and 1D KV cache intact. \textbf{vLLM (Patched)} adds device-side exit masking and post-loop KV copy to
support adaptive depth under \textbf{I1}--\textbf{I2}. For self-speculation, it
runs pilot-swept static draft-and-verify $(T_d,k)$ of $(1,2)$ on Ouro, $(4,2)$
on Huginn, and $(1,4)$ on Dory and Inkling. For per-request depth, \textbf{vLLM (Grouped)} batches
identical depth tiers via round-robin with zero padding over native CUDA graphs.
\textbf{loop-sglang}~\cite{schwethelm2026depthadaptive,schwethelm2026loopsglang}
runs v0.1.0 on Mini-SGLang as the sole open-source LoopLM runtime with native
Ouro support. We port Huginn, Dory, Inkling, and per-request depth over
identical FA3,
Triton, and MoE kernels. Fixed-depth ports reach 0.76--1.24$\times$
vLLM, including 0.82$\times$ on Ouro, and we report exact and
1-step-late$^\dagger$ (inexact; violates \textbf{I1}) modes.

\paragraph{Metrics.}
Following vLLM~\cite{kwon2023efficient} and Orca~\cite{yu2022orca}, we plot
normalized latency (ms/tok) vs.\ request rate (req/s) and compare capacity at
$3\times$ fixed-depth vLLM low-load latency.

\begin{figure}[t]
  \centering
  \includegraphics[width=\columnwidth]{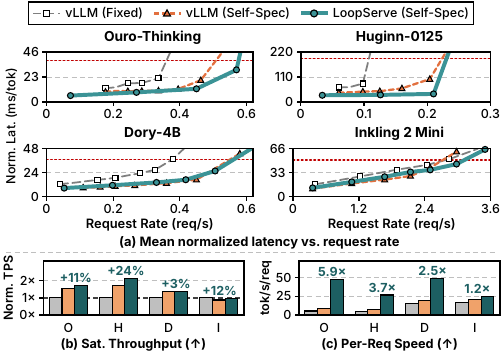}
  \caption{Adaptive self-speculative decoding on ShareGPT (\Cref{sec:eval-e2e}; O/H/D/I = Ouro/Huginn/Dory/Inkling). (a)~Normalized latency vs.\ request rate. (b)~Saturated throughput normalized to fixed-depth vLLM and (c)~in-flight decode speed; labels give speedups over static vLLM self-spec.}
  \label{fig:e2e-selfspec}
\end{figure}

\begin{figure}[t]
  \centering
  \includegraphics[width=\columnwidth]{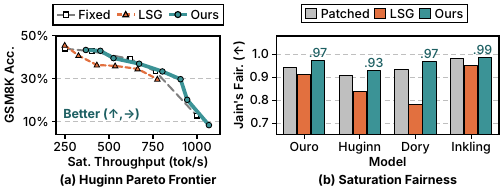}
  \caption{Serving quality beyond mean latency on GSM8K (\Cref{sec:eval-e2e}). (a)~Huginn-0125 accuracy--throughput Pareto frontier ($N{=}500$, $r{=}\infty$, flexible extract). (b)~Jain's fairness (1/TPOT) at early-exit saturation across all four models.}
  \label{fig:pareto}
\end{figure}

\subsection{End-to-End Performance}
\label{sec:eval-e2e}

\paragraph{Adaptive-depth serving (\Cref{fig:e2e-adaptive}).}
On per-step early exit (\Cref{fig:e2e-adaptive}a), \sys turns saved loop steps
into the highest capacity on all eight workloads under identical
\textbf{I1}--\textbf{I2} criteria. It achieves 2.74$\times$ geomean over
patched vLLM, 2.12$\times$ over exact loop-sglang, and 2.09$\times$ over
1-step-late loop-sglang$^\dagger$, whose extra steps offset its overlap.
Patched vLLM pads exited slots to the deepest token while paying exit-check
cost, whereas loop-sglang stalls on uncoordinated control and KV cache, falling
below fixed-depth vLLM on Ouro, Dory, and Inkling. On loop-sglang's native
Ouro, \sys gains 2.31$\times$ on GSM8K and 1.20$\times$ on ShareGPT. Against
fixed-depth vLLM, early exit wins whenever saved steps outweigh check cost.
Inkling gains 1.32$\times$ on GSM8K, whereas ShareGPT reaches 0.84$\times$,
because ShareGPT tokens exit deeper and run more 6-layer MoE coda checks. Conversely, Ouro and Dory gain 1.38--1.48$\times$ (within 0.2\,pp on GSM8K), while Huginn reaches 2.85--4.49$\times$ at its published threshold (22.4\,\% vs.\ 28.8\,\% strict accuracy) and 1.80$\times$ at iso-accuracy (\Cref{fig:pareto}a).

Under per-request depth (\Cref{fig:e2e-adaptive}b), removing exit checks turns
shallower request tiers directly into throughput. Across all eight workloads,
\sys achieves 1.69$\times$ geomean capacity over fixed-depth vLLM, 2.61$\times$
over patched vLLM, and 1.87$\times$ over loop-sglang. Against depth-grouped vLLM, \sys outperforms it on all eight workloads,
achieving 2.92$\times$ geomean overall, 4.08$\times$ (2.35--11.2$\times$) on
dense models, and 1.04--1.10$\times$ on Inkling despite upstream v0.34.0rc1
kernels. Splitting batches into 3--4 homogeneous tiers reduces GEMM
utilization, adds round-robin stalls, and cannot serve early exit or
self-speculation. Across all 16 workloads, \sys reaches 2.0$\times$ geomean
over loop-sglang and 2.7$\times$ over patched vLLM, lowering P99 latency
3.0--8.1$\times$ and TPOT 1.3--6.2$\times$. At 2$\times$--5$\times$ SLOs, it
holds 1.99--2.08$\times$ (1.11--2.31$\times$ Ouro, 1.12--7.06$\times$ ported
at 3$\times$).

\begin{figure}[t]
  \centering
  \includegraphics[width=\columnwidth]{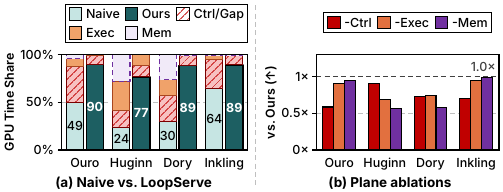}
  \caption{GSM8K breakdown and ablations (\Cref{sec:eval-ablation}). (a)~GPU wall-clock share of Naive (left) vs.\ \sys (right). (b) Plane ablation of saturation throughput normalized to \sys.}
  \label{fig:ablation}
\end{figure}

\paragraph{Self-speculative decoding (\Cref{fig:e2e-selfspec}).}
Binding self-speculation in 15 LoopSpec lines with zero core changes
(\Cref{tab:porting-effort}) tests speculative rollbacks on ShareGPT
(\Cref{fig:e2e-selfspec}a). Patched vLLM's static self-speculation (static vLLM)
fixes draft length and wastes verify compute as batch size grows, whereas
\sys's Roofline controller shifts from wavefront drafting to chunk verification
and non-speculative waves with zero KV victims. At low load, \sys reduces latency 1.35--2.14$\times$ over fixed-depth
vLLM across all models and 1.26--1.37$\times$ over static vLLM on
Ouro and Huginn, remaining within 9\,\% on Dory and Inkling before overtaking
under load. At matched latency, \sys supports 1.02--1.14$\times$ higher
capacity than static vLLM and 1.55$\times$ geomean over fixed-depth
vLLM. At saturation (\Cref{fig:e2e-selfspec}b--c), switching raises
throughput 2.8--23.8\,\% over static vLLM and decode
speed 1.2--5.9$\times$.

\begin{figure}[t]
  \centering
  \includegraphics[width=\columnwidth]{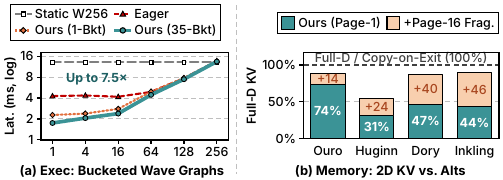}
  \caption{Execution and memory mechanisms on GSM8K (\Cref{sec:eval-ablation}). (a)~Ouro wave latency vs.\ batch size~$B$ ($L{=}512$, $\log_2$ scale) across Static~W256, Eager, and \sys bucketed graphs (1-Bkt, 35-Bkt). (b)~Step-KV vs.\ full-$D_{\max}$ / copy-on-exit.}
  \label{fig:plane-deepdive}
\end{figure}

\paragraph{Serving quality beyond mean latency.}
Sweeping Huginn's KL threshold under flexible extraction (\Cref{fig:pareto}a),
loop-sglang lowers Execution alone and yields no throughput gain over
fixed-depth vLLM once early exit activates. In contrast, \sys gains 17--49\,\%
over loop-sglang, matching $D{=}32$ within 1.0\,pp at 1.80$\times$ (12\,\% over
$D{=}24$, $\tau{=}10^{-5}$). It holds 29.8\,\% accuracy at 907\,tok/s
without $D{=}8$'s 12.8\,\% cliff, making early exit viable for serving. On
fairness (\Cref{fig:pareto}b), \sys reduces $d{=}1$ latency 1.9--4.8$\times$
without starving deep requests, achieving the highest Jain's fairness.

\subsection{Performance Breakdown}
\label{sec:eval-ablation}

\paragraph{Three-bubble reduction (\Cref{fig:ablation}a).}
On GSM8K, \sys raises active-kernel GPU time from 24--64\,\% under same-vLLM
exact step batching (Naive) to 77--90\,\% (1.4--3.2$\times$) by wall-clock
accounting. Execution and memory waste fall below 1.1\,\% on Ouro, Dory, and
Inkling, and control overhead stays $<$0.9\,\% (\Cref{fig:placement-scale}a),
leaving 9--12\,\% kernel gaps and Huginn's 11.4\,\% cohort wait.

\paragraph{Plane-by-plane ablations (\Cref{fig:ablation}b).}
Disabling one plane drops throughput up to 26--44\,\% on the models it
bottlenecks. Keeping C++ control, $-$Exec drops deep-coda Huginn and Dory
26--31\,\%, and $-$Mem drops KV-bound Huginn and Dory 42--44\,\%. Python control
with graph relaunch ($-$Ctrl) drops Ouro 41\,\%, showing every plane is
necessary as bottlenecks shift.

\paragraph{Mechanism analysis (\Cref{fig:plane-deepdive}).}
On Execution (\Cref{fig:plane-deepdive}a), bucketed waves decouple KV from GEMM
padding to outperform static and eager dispatch. Query clamping removes wasted
KV reads, lowering Static~W256 latency 1.6--5.7$\times$ at one bucket. Adding
35 buckets trims GEMM padding 1.1--1.3$\times$ ($B{\le}64$) and outperforms
Eager 1.8--2.4$\times$ ($B{\le}16$) on Ouro, while cohort tuning adds 16\,\% on Huginn
($P{=}4$) and avoids a 25\,\% loss on Dory ($P{=}8$). On Memory
(\Cref{fig:plane-deepdive}b), page-size-1 aliasing keeps 26--69\,\% step-KV
savings where 16-token blocks incur 14--46\,pp fragmentation,
losing 75--81\,\% of those savings on Dory and Inkling. This doubles Huginn's batch size and
reduces preemptions 4--14$\times$ at $<$0.32\,\% recompute, letting 24\,GB
outperform 63\,GB $-$Mem.

\subsection{Generality, Overhead, and Correctness}
\label{sec:eval-analysis}

\begin{table}[t]
  \centering
  \caption{Additive porting effort ($M + N + K$) in \sys (\Cref{sec:eval-analysis}). Models bind declaratively via LoopSpec with zero model-specific branches, adding new state primitives once.}
  \label{tab:porting-effort}
  \scriptsize
  \renewcommand{\arraystretch}{1.12}
  \setlength{\tabcolsep}{1.8pt}
  \setlength{\aboverulesep}{0pt}
  \setlength{\belowrulesep}{0pt}
  \begin{tabular}{@{}
      >{\raggedright\arraybackslash}m{0.84in}
      >{\centering\arraybackslash}m{0.36in}
      >{\centering\arraybackslash}m{0.48in}
      >{\centering\arraybackslash}m{0.44in}
      >{\raggedright\arraybackslash}m{1.00in}
    @{}}
    \toprule
    \rule{0pt}{2.4ex}\textbf{Model / Policy}
      & \rule{0pt}{2.4ex}\textbf{vLLM}\newline{\color{black!60}\fontsize{6.0}{6.8}\selectfont Model}
      & \rule{0pt}{2.4ex}\textcolor{tblexec}{\textbf{LoopSpec}}\newline{\color{black!60}\fontsize{6.0}{6.8}\selectfont Decl.}
      & \rule{0pt}{2.4ex}\textcolor{tblmem}{\textbf{Core C++}}\newline{\color{black!60}\fontsize{6.0}{6.8}\selectfont Runtime}
      & \rule{0pt}{2.4ex}\textbf{Reuse Scope}\newline{\color{black!60}\fontsize{6.0}{6.8}\selectfont Across $M, N, K$} \\[3pt]
    \midrule
    \multicolumn{5}{@{}l@{}}{\rule[-0.6ex]{0pt}{2.8ex}\textit{\textbf{(a) Models ($M$):} initial \textsf{Base}, then additive ports}} \\
    \textbf{Ouro-Thinking}
      & 481 & \textbf{34} & Base & All 3 modes\\[1.5pt]
    \rowcolor{black!4}
    \textbf{Huginn-0125}
      & 1,263 & \textbf{15} & Base & All 3 modes \\[1.5pt]
    \textbf{Dory-4B}
      & 406 & \textbf{49} & \textbf{0} & All 3 modes (+46 Py) \\[1.5pt]
    \rowcolor{black!4}
    \textbf{Inkling~2 Mini}
      & 1,808 & \textbf{122} & +232 & All 3 modes (conv state) \\[2.5pt]
    \midrule
    \multicolumn{5}{@{}l@{}}{\rule[-0.6ex]{0pt}{2.8ex}\textit{\textbf{(b) Policies ($N, K$):} shared LoopSpec; zero core C++ changes}} \\
    \textbf{Gate / KL / Ent.}
      & -- & \textbf{23/22/21} & \textbf{0} & All 4 models (0 forks) \\[1.5pt]
    \rowcolor{black!4}
    \textbf{Request Depth}
      & -- & \textbf{9} & \textbf{0} & All 4 models (0 forks) \\[1.5pt]
    \textbf{Self-Speculation}
      & -- & \textbf{15} & \textbf{0} & All 4 models (Base FSM) \\[1.5pt]
    \rowcolor{black!4}
    \textbf{2D KV Policies}
      & -- & \textbf{57} & \textbf{0} & All 4 models (Base pool) \\[2.5pt]
    \bottomrule
  \end{tabular}
\end{table}

\begin{figure}[t!]
  \centering
  \includegraphics[width=\columnwidth]{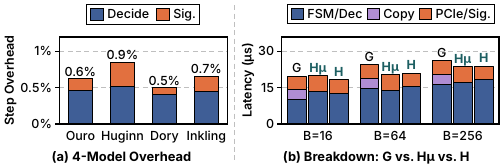}
  \caption{Control overhead and placement on GSM8K (\Cref{sec:eval-analysis}). (a)~Exposed Step Layer share of wave time at $B{=}64$. (b)~Per-wave control latency on Ouro for 2-pass GPU ($G$), standalone host ($H\mu$), and \sys ($H$).}
  \label{fig:placement-scale}
\end{figure}

\paragraph{Porting effort and additive scaling (\Cref{tab:porting-effort}).}
LoopSpec and load-time validation let one runtime serve all four models and
three modes, including Inkling early exit and self-speculation, without core
C++ edits for existing state classes. Over \textsf{Base}, Dory-4B adds 49
LoopSpec and 46 Python nGPT~\cite{loshchilov2025ngpt} lines, while modes and
2D KV bind in 9--57 lines. New \emph{runtime primitives} alone change core C++.
Extending to 512 slots took 344 lines, and Inkling's
attention-residual~\cite{kimi2026attnres} and short-conv state took 232
reusable lines atop vLLM's 1,808-line model, vs.\ 63 per-model edits in 11
loop-sglang files. Multi-loop or per-step-adapter models would need a one-time weight-grouped packing extension.

\paragraph{Control overhead and placement (\Cref{fig:placement-scale}).}
Pinning Step State to one host core keeps overhead at 0.50--0.85\,\% at
$B{=}64$ (\Cref{fig:placement-scale}a). Ouro, Dory, and Inkling stay under
0.7\,\% without bypass, while Huginn uses non-cohort fast-continue on 40.9\,\%
of $P{=}4$ waves. Across $B{=}16$--256 (\Cref{fig:placement-scale}b), \sys
($H$, 18--24\,$\mu$s) tracks $H\mu$ and matches PCIe-bound GPU control ($G$,
20--26\,$\mu$s)~\cite{liu2025drex,da2026vskipper}. Even a 1-pass GPU lower
bound saves only 8--10\,$\mu$s, confirming one host core matches GPU speed
while keeping admission and 2D KV unified.

\paragraph{Unified coordination.}
Throughput gains come from \sys's three mechanisms (\Cref{fig:ablation}b),
while single-pass commits enforce \textbf{I1}--\textbf{I2} and protect tail
latency. Across 80--99\,\% cross-plane waves, splitting the commit into separate passes atop our
C++ core, waves, and 2D KV adds 1.5\,K--76.6\,K barriers and grows
C$\leftrightarrow$E wait 1.4--2.2$\times$ (2.5$\times$ P99). Python
host control ($-$Ctrl) costs up to 41\,\%. Barriers raise Huginn ShareGPT P99
TPOT 41.7\,\% and reduce Dory throughput 2.4--3.9\,\%. Under 16--32\,GB KV,
they raise P99 TPOT 24.2\,\% on Ouro and 52--85\,\% on Huginn at 3.3--3.7\,\%
loss, showing unified commits prevent tail spikes.

\paragraph{Fixed-depth parity.}
The Step Layer adds negligible cost to fixed-depth serving, matching vLLM
within 8\,\% saturation throughput (0.92--1.08$\times$) and 0.88--1.03$\times$
low-load latency on GSM8K. Minor gaps stem from Ouro's short waves and non-fused
Inkling convolutions.

\paragraph{Exactness verification.}
In greedy batch-1 decoding, \sys matches HuggingFace and vLLM 100\,\% across
all four models and modes, including rollbacks and Inkling's in-place
short-conv state. Across 2.85\,M GSM8K tokens, 4,982 preemptions, 44.5\,K
reclaims, and 97\,K checks, counters confirm zero extra steps, KV errors, or
leaks (\textbf{I1}--\textbf{I2}). Batched accuracy matches patched vLLM within
0.2--1.6\,pp from batch-composition variance. Mean exit step matches exact
loop-sglang within 0.01, while 1-step-late adds 0.68--1.02 steps, alters
96.8--100\,\% of outputs, shifts accuracy by $-$1.0 to $+$1.8\,pp, and corrupts
in-place short-conv or last-loop KV. Enforcing exact \textbf{I1} preserves
semantics while avoiding 23.2\,\% wasted steps, speeding Ouro exits
1.29--1.30$\times$.

\section{Related Work}
\label{sec:related}

\paragraph{Early-exit and adaptive-depth serving.}
DREX~\cite{liu2025drex} runs device-decided early exit over 1D KV cache, where
GPU control cannot own host admission or 2D KV aliasing (\textbf{I1}--\textbf{I2}). FREE~\cite{bae2023free},
EE-LLM~\cite{chen2024eellm}, AdaDecode~\cite{wei2025adadecode}, and
CALM~\cite{schuster2022confident} optimize single-request early exit,
Apparate~\cite{dai2024apparate} releases early outputs while running all
layers, and vSkipper~\cite{da2026vskipper} skips layers at fixed batch size.
Recent LoopLM serving
systems~\cite{bae2025mixtureofrecursions,schwethelm2026depthadaptive,schwethelm2026loopsglang,lu2026exactloop,infermatrix2026vllmrlt}
and self-speculation~\cite{ha2026wavefront,cho2026loopspec,liu2026loopahead,du2026copyloop,fishman2026dory}
target single requests or execution alone (\Cref{sec:motiv-missing}),
whereas \sys unifies models, modes, and 2D KV under \textbf{I1}--\textbf{I2}.

\paragraph{LLM serving systems and KV management.}
Inter-token systems pair continuous batching and chunked
prefill~\cite{yu2022orca,agrawal2024sarathi} with 1-iteration-late host
overlap~\cite{kwon2023efficient,zheng2024sglang,zhu2025nanoflow}, while
speculative systems verify separate draft and target
models~\cite{miao2024specinfer,li2024eagle}. BatchMaker~\cite{gao2018batchmaker}
and dynamic-graph runtimes~\cite{neubig2017dynet,xu2018cavs} batch cellular ops
over 1D state without 2D KV aliasing or \textbf{I1}--\textbf{I2}, while GPU
schedulers span host~\cite{ng2023paella} and device
control~\cite{liu2025drex,da2026vskipper}. Prior KV systems manage paged 1D
caches and recompute-aware
preemption~\cite{kwon2023efficient,zhang2025jenga,abhyankar2024infercept} or
looped KV aliasing and
compression~\cite{mishra2026enabling,zhou2026loopkv,yang2026flashloop,kim2026residualquant}.
\sys adds a Step Layer unifying loop steps and 2D KV.

\section{Conclusion}
\label{sec:conclusion}

We present \sys, an intra-token serving system for LoopLMs.
By unifying a Control Core, bucketed waves, and 2D KV over Step State and
LoopSpec, \sys keeps overhead under 0.9\,\% with exact per-step semantics
without per-model forks. Across four models, it achieves 2.0$\times$ geomean
higher capacity than loop-sglang and 2.7$\times$ over patched vLLM while
binding self-speculation in 15 lines. Treating the loop step as a serving
boundary turns adaptive depth into a reusable runtime layer.

\bibliographystyle{plainurl}
\bibliography{references}

\end{document}